\documentclass[aps,prl,reprint,superscriptaddress,longbibliography,floatfix,raggedbottom,nofootinbib]{revtex4-2}
\usepackage{iftex}
\ifXeTeX
  \usepackage{xeCJK}
\fi
\usepackage{amsmath,amssymb,bm,graphicx,booktabs}
\usepackage[scr=boondox]{mathalpha}
\usepackage{tabularray}
\usepackage{xcolor}
\newcommand{\ii}{\mathrm{i}}
\newcommand{\R}{\bm{\mathrm{r}}}
\usepackage{hyperref}
\hypersetup{colorlinks=true,allcolors=blue}
\DeclareRobustCommand{\suppref}[1]{Supp.~\hyperlink{cite.Supplementary}{#1}}
\renewcommand{\c}{\ensuremath{\mathrm{c.c.}}}

\makeatletter
\renewcommand{\p@subsection}{}
\makeatother

\begin{document}
\setcounter{secnumdepth}{2}
\renewcommand{\thefootnote}{\fnsymbol{footnote}}
\title{Generalized quantum geometric rectifier with auxiliary fields}

\author{Timsy T. Lin}
\thanks{These authors contributed equally to this work.}
\affiliation{Department of Physics, The Hong Kong University of Science and Technology,
Clear Water Bay, Kowloon, Hong Kong}

\author{Zhi-Chun Ouyang}
\thanks{These authors contributed equally to this work.}
\affiliation{Department of Physics, The Hong Kong University of Science and Technology,
Clear Water Bay, Kowloon, Hong Kong}

\author{Jin-Xin Hu} 
\thanks{jxhu@tias.ac.cn}
\affiliation{Tsientang Institute for Advanced Study, Zhejiang 310024, China}
\affiliation{Department of Physics, The Hong Kong University of Science and Technology,
Clear Water Bay, Kowloon, Hong Kong}

\author{K. T. Law}
\thanks{phlaw@ust.hk}
\affiliation{Department of Physics, The Hong Kong University of Science and Technology,
Clear Water Bay, Kowloon, Hong Kong}

\begin{abstract}

Quantum geometry (QG) has attracted widespread attention in recent years due to its rich physical properties. In intrinsic transport, it characterizes how current responds to electric and optical fields. In this work, we extend the conventional QG parameter space by defining generalized quantum geometry (G-QG). This enables the generation of transport signals for a richer set of physical quantities. Specifically, we characterize the fingerprints of different altermagnetic orders using rectification. Meanwhile, first-principles calculations demonstrate that an appropriately chosen rectification construction can also reveal crystalline symmetries. Finally, we discuss the utility of G-QG-based rectification in identifying magnetic symmetry along with evaluating spin and orbital magnetization contributions in symmetry-protected Weyl semimetals. These results highlight the importance of establishing G-QG as a design principle for rectifiers capable of detecting internal properties across multiple systems.

\end{abstract}
\maketitle

%\footnotetext[1]{These authors contributed equally to this work.}
%\footnotetext[2]{jhuphy@ust.hk}
\renewcommand{\thefootnote}{\arabic{footnote}}

\section{Introduction}
\label{sec1}

Quantum geometry (QG) has recently attracted intense interest owing to its role in shaping transport beyond the linear-response regime~\cite{gao2026quantum,Liu2025QGReview}. The Berry connection acts as a $U(1)$ gauge field associated with the phase degree of freedom in Hilbert space, while the quantum geometric tensor (QGT) captures the corresponding gauge-invariant geometric information. The real and imaginary parts of the QGT represent the quantum metric (QM) and the Berry curvature (BC), respectively~\cite{ProvostVallee1980,Berry1984,Ma2010QGT}. BC gives rise to an anomalous velocity that underlies linear Hall transport~\cite{TKNN1982,SundaramNiu1999,Xiao2010}. BC multipoles also govern nonlinear Hall effects~\cite{SodemannFu2015,ZhangLaw2023,Li2024Quadrupole}, while the QM provides intrinsic mechanisms for nonlinear response~\cite{Gao2014,Chen2024CrossHall,Qiang2025} and contributes to the superfluid density of flat-band superconductors~\cite{ChenLaw2024,HuHuang2025Superfluid,PeottaTorma2015}. Experimental signatures of these geometric contributions have been reported in nonlinear transport and in superfluid stiffness~\cite{Gao2023Metric,Wang2023Metric,Tanaka2025Superfluid,Liu2026}. Together, these developments establish QG as a link between the internal structure of electronic states and their transport response to driving sources.

\begin{figure}[!t]
	\centering
	\includegraphics[width=\columnwidth]{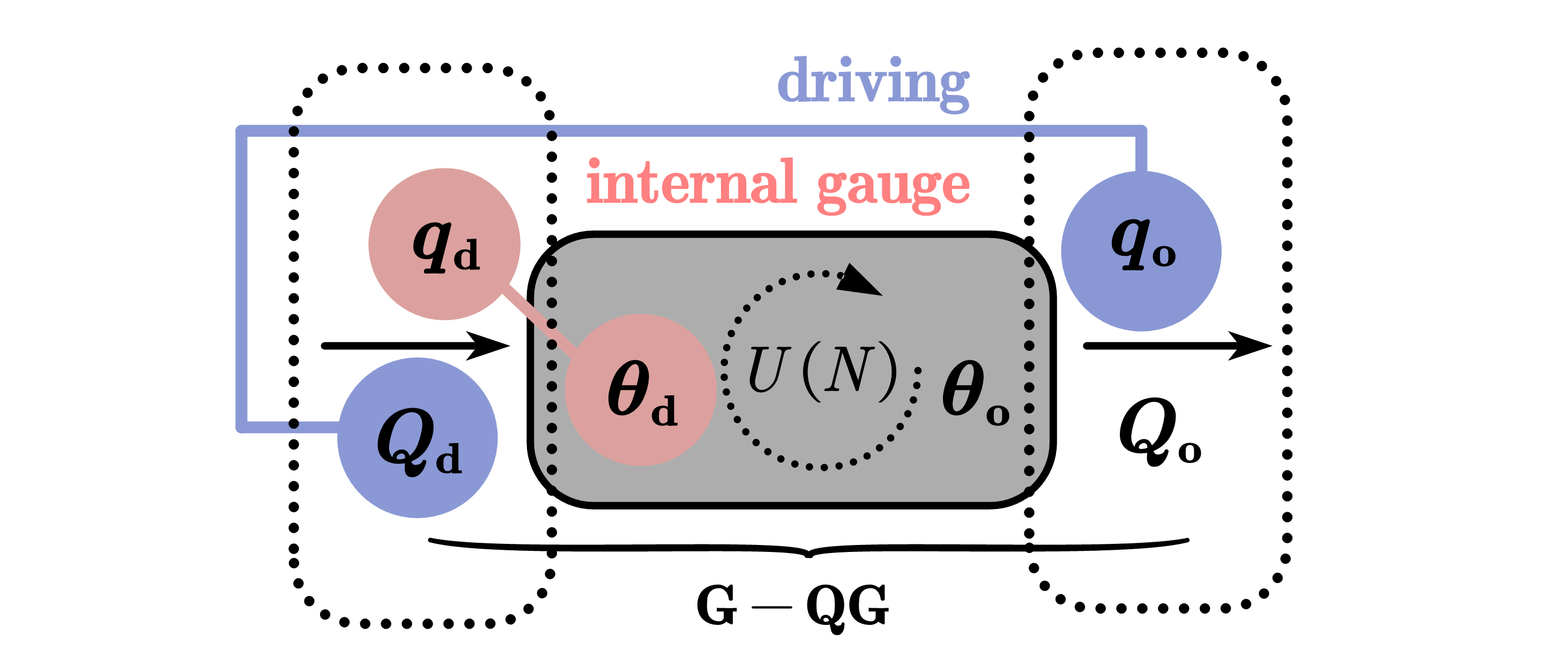}
	\caption{Response theory based on G-QG.}
	\label{fig1}
\end{figure}

Here, we consider transport in the presence of two distinct driving sources: a drive field and an auxiliary field coupled to different electronic degrees of freedom. Their joint action introduces an additional $U(N)$ gauge structure in Hilbert space (Sec.~\ref{sec2} and Fig.~\ref{fig1}), the geometric information of which is not captured by the conventional Berry connection. This motivates extending the conventional Berry-connection definition beyond momentum space to an arbitrary parameter space associated with the coupling to driving sources. This extension also directly motivates the introduction of generalized quantum geometry (G-QG), described by a generalized quantum geometric tensor (G-QGT) defined in a mixed parameter space. Its real and imaginary parts represent the generalized quantum metric (G-QM) and the generalized Berry curvature (G-BC), respectively. On this basis, we develop a semiclassical framework for nonlinear transport and propose rectification construction using two distinct driving sources to highlight DC contributions of G-QG and probe the internal electronic properties of the system.

Specifically, rectification induced by coupled $\bm{E}$ and $\bm{B}$ fields can probe magnetic symmetry and material properties associated with topological nodes protected by magnetic symmetry. By analyzing the rectification signals for different altermagnetic (AM) orders~\cite{WuZhang2004,Wu2007Pomeranchuk,Smejkal2022Altermagnetism,Wang2026KV2Se2O,Lee2024MnTe,Krempasky2024MnTe,Long2026CrSb}, we extract fingerprints of their magnetic symmetry. For multilayer interfaces in two-dimensional (2D) systems, $\bm{E}E^z$ rectification combines an in-plane drive field with an out-of-plane polarization field and can yield signals with higher angular-spectral resolution. Calculations and numerical analyses further estimate the magnitude ranges relevant to observing these signals. These case studies demonstrate the ability of G-QG-based rectifiers to characterize internal material properties.

We first discusses semiclassical transport and, within this framework, the complete longitudinal intrinsic transport contributions in the clean limit in Sec.~\ref{sec2}. Then we present the full set of transport channels: the band-normalized G-QM dipole and the electric-field correction to the G-BC under rectification construction. Sec.~\ref{sec3} examines symmetry fingerprints in the angular spectra of isolated and coupled AM/topological-insulator (TI)~\cite{QiZhang2011} heterostructure interfaces under $\bm{E}\bm{B}$ rectification, together with $\bm{E}E^z$ rectification in the coupled case. Density functional theory (DFT)~\cite{HohenbergKohn1964,KohnSham1965,Giannozzi2017QE,Souza2001,Marzari2012,Pizzi2020Wannier90} calculations further yield angular spectra of the charge current that reflect the crystalline symmetry of nonmagnetic Janus SNbSe. We also develop a non-Abelian framework~\cite{Ma2010QGT,WilczekZee1984} to treat degenerate and quasi-degenerate band subspaces. Finally, we examine how rectification signals probe magnetic symmetry and spin/orbital magnetization features in a symmetry-protected Weyl semimetal~\cite{Xu2015TaAs,Kuroda2017Mn3Sn,Liu2019Co3Sn2S2}.

\section{Generalized quantum geometry}
\label{sec2}

We begin with a comprehensive Hamiltonian $\mathscr{H}=\mathcal{H}_0+\sum_{\mathrm{driving}}\bm{Q}_{\mathrm d}(t)\cdot\bm{q}_{\mathrm d}+\sum_{\mathrm{observable}}\bm{Q}_{\mathrm o}(t)\cdot\bm{q}_{\mathrm o}$, where $\mathcal{H}_0$ is an unperturbed Hamiltonian with eigenvalues $\varepsilon_i$ and eigenstates $|i\rangle$. The external driving sources (generalized forces) $\bm{Q}_{\mathrm d}$ couple to the operators $\bm{q}_{\mathrm d}$, while the internal sources $\bm{Q}_{\mathrm o}$ couple to the observables $\bm{q}_{\mathrm o}$. The subscripts $\mathrm d$ and $\mathrm o$ denote the driving source and observable, respectively. For the matrix element $\bm{q}_{\mathrm o,ij}^a=\langle i|\partial_{Q^a_{\mathrm o}}\mathcal{H}|j\rangle$, perturbation theory gives

\begin{equation}
	q_{\mathrm o,ij}^a=\partial_{Q_{\mathrm o}^a}\langle i|\mathcal{H}_0|i\rangle\delta_{ij}+\ii\varepsilon_{ij}\mathcal{A}_{ij}^a(1-\delta_{ij})
	\label{eq1}
\end{equation}

\begin{table}[!t]
	\centering
	\caption{Classification of the G-QGT.\hfill}
	\label{table1}
	\small
	\begin{tblr}{
			width = \linewidth,
			colspec = {X[-1,l,m] *{2}{X[-1,c,m]}},
			colsep = 2pt, rowsep = 0pt, stretch = 1.3,
			rulesep = \dimexpr\doublerulesep-\arrayrulewidth\relax,
			hline{1,Z} = {1}{-}{\arrayrulewidth},
			hline{1,Z} = {2}{-}{\arrayrulewidth},
			hline{2} = {\arrayrulewidth},
		}
		$\{\bm{Q}_{\mathrm d},\bm{Q}_{\mathrm o},\bm{\theta}_{\mathrm d},\bm{\theta}_{\mathrm o}\}$ & $\bm q_{\mathrm d}\quad\bm q_{\mathrm o}$ &  \\
		$\{e\bm E$,$\hbar\bm k$,$\bm k$,$\bm{\lambda}\,[\mathrm{s}\cdot\mathrm{m}^{-1}]\}$ & $\bm r\quad\bm v$ & QGT \\
		$\{e\bm E$,$\bm B$,$\bm k$,$\bm\theta$\} & $\bm r\quad\bm \sigma$ & M-QGT\\
		$\{\bm B$,$\hbar\bm k$,$\bm\theta$,$\bm{\lambda}\,[\mathrm{s}\cdot\mathrm{m}^{-1}]\}$ & $\bm \sigma+\bm{r}\times m\bm{v}\quad\bm v$ & \\
		$\{eE^z$,$\hbar\bm{k}$,$\bm{k}$,$\bm{\lambda}\,[\mathrm{s}\cdot\mathrm{m}^{-1}]\}$ & $z\quad \bm{v}$ & G-QGT \\
		$\{\bm u,\bm B,\eta\,[\mathrm{eV}^{-1}],\bm\theta\}$ & $\bm F\quad\bm\sigma$ & \\
		$\cdots$&$\cdots$&$\cdots$\\
	\end{tblr}
\end{table}

Here, $a,b,c$ are spatial indices, $\varepsilon_{ij}=\varepsilon_i-\varepsilon_j$, $q_{ij}=\langle i|q|j\rangle$, and $\bm{\mathcal{A}}_{ij}=\ii\langle i|\partial_{\bm{Q}_{\mathrm o}}j\rangle$ is the generalized Berry connection defined in the $\bm{Q}_{\mathrm o}$ parameter space. The generalized Berry connection characterizes the influence of the driving source on the unperturbed state of the system. This influence has two aspects. One is the correction induced by the driving source $\bm{Q}$. This influence can be described using the Kubo formula~\cite{Kubo1966}, density-matrix kinetic theory~\cite{Das2023}, or semiclassical dynamics along with the Boltzmann equation~\cite{Xiao2010,Jia2024}. Such corrections have received extensive attention in nonlinear transport and nonequilibrium studies. The other is the internal gauge associated with $\bm{q}$, which suggests a complementary gauge contribution of the response alongside this established treatment.

Specifically, we consider a $U(N)$ gauge transformation of an unperturbed state, i.e., $|\tilde i\rangle=e^{\ii\bm{\theta}_{\mathrm o}\cdot\bm{q}_{\mathrm o}}|i\rangle$. $N$ denotes the dimension of Hilbert space and $\bm{q}_{\mathrm o}$ is the generator. It gives $|\partial_{\theta_{\mathrm o}^a}\tilde i\rangle=\ii q_{\mathrm o}^a|\tilde i\rangle$. We then define the G-QGT $\bm T_{\mathrm{od},i}$ using the projection operator as

\begin{equation}
	\begin{aligned}
		T_{\mathrm{od},i}^{ab}=&\hbar\langle\partial_{\theta_{\mathrm o}^a} \tilde{i}|({\rm{id}}-|\tilde{i}\rangle\langle\tilde{i}|)|\partial_{Q_{\mathrm d}^b}\tilde{i}\rangle\\
		=&-\ii \hbar\sum_j^{i\neq j}\frac{q^a_{\mathrm o,ij}q^b_{\mathrm d,ji}}{\varepsilon_{ij}}
	\end{aligned}
	\label{eq2}
\end{equation}

The G-QGT captures gauge-invariant contributions from the effects of the driving source and the internal transformations generated by the conjugate operator on the quantum state. By analogy with the QGT, its real and imaginary parts define the G-QM $\mathfrak{D}_{\mathrm{od},i}^{ab}$ and G-BC $\Omega_{\mathrm{od},i}^{ab}$, respectively:

\begin{equation}
	\begin{aligned}
	\mathfrak{D}_{\mathrm{od},i}^{ab}&=\operatorname{Re}T_{\mathrm{od},i}^{ab}=-\frac{\ii\hbar}{2}\sum_j^{i\neq j}\frac{q^a_{\mathrm o,ij}q^b_{\mathrm d,ji}-q^b_{\mathrm d,ij}q^a_{\mathrm o,ji}}{\varepsilon_{ij}}\\
	\Omega_{\mathrm{od},i}^{ab}&=-2\operatorname{Im}T_{\mathrm{od},i}^{ab}=\hbar\sum_j^{i\neq j}\frac{q^a_{\mathrm o,ij}q^b_{\mathrm d,ji}+q^b_{\mathrm d,ij}q^a_{\mathrm o,ji}}{\varepsilon_{ij}}
	\label{eq3}
	\end{aligned}
\end{equation}

The upper and lower expressions give the G-QM and G-BC, respectively. Note that we can also treat $\bm{q}_{\mathrm d}$ as the generator, with $|\tilde{i}\rangle = e^{-\ii\bm{\theta}_{\mathrm d}\cdot\bm{q}_{\mathrm d}}|i\rangle$. It can then be verified that $\langle \tilde{i}|q_{\mathrm o}^a({\rm{id}} - |\tilde{i}\rangle\langle\tilde{i}|) |\partial_{Q_{\mathrm d}^b}\tilde{i}\rangle = \langle \partial_{Q_{\mathrm o}^a}\tilde{i}|({\rm{id}} - |\tilde{i}\rangle \langle\tilde{i}|)q_{\mathrm d}^b|\tilde{i}\rangle$. This relation expresses reciprocity between observables and external driving sources, consistent with the Maxwell relations used in response theory~\cite{Xiao2022Spin}. This also means that a complete description of the G-QGT requires a comprehensive conjugate parameter family $\{\bm{Q}_{\mathrm d},\bm{Q}_{\mathrm o},\bm{\theta}_{\mathrm d},\bm{\theta}_{\mathrm o}\}$ to provide a well-defined extension of the parameter space. Specifically, if $\bm{Q}_{\mathrm d}$ denotes the external electric field $\bm{E}$ and $\bm{Q}_{\mathrm o}=\hbar\bm{k}$ describes the coupling between the internal velocity operator and momentum, the definition in Eq.~\ref{eq2} recovers the conventional QGT defined over the full $\bm{k}$ space. If an external Zeeman field is coupled through $\bm{Q}_{\mathrm o}\propto\bm{B}$, we obtain the conventional mixed quantum geometric tensor (M-QGT)~\cite{Xiang2025Zeeman}. Therefore, the extension to an arbitrary G-QGT is flexible. For example, beyond the conventional QGT and M-QGT, $\bm{Q}_{\mathrm d}/\bm{q}_{\mathrm d}$, analogous to stress and strain $\bm{F}/\bm u$, are also common conjugate quantities~\cite{SukhachovRostami2020Acoustogalvanic,Matsumoto2025Acoustogalvanic}. In strain experiments, $\bm{F}$ can be chosen as $\bm{Q}_{\mathrm d}$, while in processes such as epitaxial growth, strain $\bm u$ becomes the generalized force $\bm{Q}_{\mathrm d}$. Furthermore, the orbital magnetization can also be represented using $\bm {Q}_{\mathrm d}\cdot\bm{ q}_{\mathrm d}\propto \bm{B}\cdot\bm L$, where $\bm L=\bm r\times m\bm v$~\cite{Xiao2010}. Based on this common structure, we define the response Hamiltonian as $\mathcal{H}=\mathcal{H}_0+\sum_{\mathrm{driving}}\bm{Q}_{\mathrm d}(t)\cdot\bm{q}_{\mathrm d}$, which includes the unperturbed Hamiltonian and all external sources driving the response of the internal observables. Table~\ref{table1} presents the general framework of this extension and provides a range of choices of driving sources for the rectification construction discussed below.

%\subsection{Semiclassical theory}
%\label{sec2.1}
\vspace{3em}

\textit{Semiclassical theory}---In the relaxation-time approximation~\cite{Xiao2010,Jia2024}, the Boltzmann equation is $\partial_t f_i+\partial_t\bm k\cdot\nabla_{\bm k}f_i=\gamma(f_i^{(0)}-f_i)$, where $\gamma=\tau^{-1}$. Here $f_i^{(0)}=[e^{\beta(\widetilde\varepsilon_i-\mu)}+1]^{-1}$ is the Fermi distribution including the energy correction, while $f_{i,0}^{(0)}=[e^{\beta(\varepsilon_i-\mu)}+1]^{-1}$ is the equilibrium Fermi distribution of $\mathcal H_0$, with $\beta=(k_BT)^{-1}$ and Fermi energy $\mu$. We consider a spatially uniform mono-harmonic driving source $\bm Q(t)=\bm Q(\omega)e^{\ii\omega t}+\c$ for $\mathcal H=\mathcal H_0+\bm Q\cdot\bm q$, with $\bm Q(-\omega)=\bm Q^*(\omega)=\bm Q(\omega)$. One should also note that for $n\ge1$, $f_i^{(n)}$ is the complete correction of total field order $n$, including the energy corrections, obtained from this Boltzmann equation. For a mono-harmonic drive, $f_i^{(n)}(t)=\sum_mf_i^{(n)}(m\omega)e^{\ii m\omega t}$, with $m=-n,-n+2,\ldots,n$. The recurrence follows from $\hbar\partial_t\bm k=-\sum_aQ^a\langle\nabla_{\R}q^a\rangle_i$~\cite{SundaramNiu1999,Xiao2010} and is given in \suppref{A}.

As we mentioned above, the $n$th-order correction to the distribution function from the Boltzmann equation contains terms from scattering and energy correction. Meanwhile, whether intrinsic 2nd-order transport has a finite longitudinal contribution has long been debated. Different theoretical treatments of 2nd-order transport have reached different conclusions~\cite{Das2023,Kaplan2024,Jia2024,Qiang2025}. Experimental measurements provide evidence for 2nd-order longitudinal transport~\cite{Wang2023Metric}. For example, a nonzero 2nd-order longitudinal charge conductivity has been extracted from zero-field 2nd-harmonic measurements in MnBi$_2$Te$_4$~\cite{Wang2023Metric} and a Rashba electron gas \cite{doi:10.1126/science.adq3255}. Meanwhile, nonzero 2nd-order longitudinal currents are also predicted in QM-based theories and observed in topological antiferromagnets~\cite{Das2023,Kaplan2024,Wang2023Metric}.  Here, we show that, for a system in the clean limit, scattering and intrinsic transport mechanisms can jointly produce a finite, $\tau$-independent 2nd-order charge current dominated by the band-normalized G-QM. This effect plays an important role in the results for the rectified current in~\ref{sec3}. The 1st-order distribution correction is (see \suppref{A})~\cite{Zhong2016}:

\begin{equation}
\begin{aligned}
f_i^{(1)}(\omega)
&=\frac{\hbar^{-1}\sum_aQ^a(\omega)\mathcal{F}_{a,i}^{(0)}
+\gamma(\partial_{\varepsilon_i}f_{i,0}^{(0)})\delta\varepsilon_i^{(1)}(\omega)}{\widehat{\omega}}\\
&\xrightarrow{\omega\tau\gg1}
\sum_a\frac{Q^a(\omega)\mathcal{F}_{a,i}^{(0)}}{\ii\hbar\omega}
\end{aligned}
\label{eq4}
\end{equation}

Here $\mathcal{F}_{a,i}^{(0)}=\sum_b\langle\partial_{\R^b}q^a\rangle_i\partial_bf_{i,0}^{(0)}$ is the zero-field value of $F_{a,i}^{(0)}=\sum_b\langle\partial_{\R^b}q^a\rangle_i\partial_bf_i^{(0)}$, which describes the conversion between spatial and generalized coordinates. We use $\partial_a=\partial/\partial k_a$ and $\widehat{m\omega}=\gamma+\ii m\omega$. The second term vanishes in the clean limit $\omega\tau\gg1$. Combining the first term of Eq.~\ref{eq4} with the G-BC and band-normalized G-QM terms gives the DC and 2nd-harmonic response kernels from the 1st-order ($m=\pm1$) distribution contribution as $\delta\langle q^a_o\rangle_{m=1} (t)=\sum_\ell\Xi^{abc}_{\ell\omega}Q^b(\omega)Q^c(\omega)$ (see \suppref{A}):

\begin{subequations}\label{eq5}
\begin{equation}
\begin{aligned}
\Xi_{2\omega}^{abc}
=&\frac{1}{\hbar}\sum_i\Biggl[\frac{\Omega_{\mathrm o,i}^{ab}}{\hbar}\left(\frac{\mathcal{F}_{c,i}^{(0)}}{\widehat{\omega}}e^{2\ii\omega t}+\c\right)\\
&+\ii\omega\bar{\mathfrak{D}}_{\mathrm o,i}^{ab}\left(\frac{\mathcal{F}_{c,i}^{(0)}}{\widehat{\omega}}e^{2\ii\omega t}-\c\right)\Biggr]
\end{aligned}
\label{eq5a}
\end{equation}
\begin{equation}
\begin{aligned}
\Xi_{0}^{abc}
=&\frac{1}{\hbar}\sum_i\Biggl[\frac{\Omega_{\mathrm o,i}^{ab}}{\hbar}\left(\frac{\mathcal{F}_{c,i}^{(0)}}{\widehat{\omega^*}}+\c\right)\\
&+\ii\omega\bar{\mathfrak{D}}_{\mathrm o,i}^{ab}\left(\frac{\mathcal{F}_{c,i}^{(0)}}{\widehat{\omega^*}}-\c\right)\Biggr]
\end{aligned}
\label{eq5b}
\end{equation}
\end{subequations}

Here, $\Omega_{\mathrm o,i}^{ab}$ is the G-BC, and $\bar{\mathfrak{D}}_{\mathrm o,i}^{ab}=-\ii\hbar\sum_j^{i\ne j}(q_{\mathrm o,ij}^{a}q_{ji}^b-q_{ij}^bq_{\mathrm o,ji}^{a})/\varepsilon_{ij}^2$ is the band-normalized G-QM. For the charge current driven by an electric field, i.e., $\bm q_{\mathrm o}/\bm{Q}\cdot\bm{q}=\bm{v}/e\bm{E}\cdot\bm r$, the response kernel having a longitudinal contribution takes the form of Eq.~\ref{eq6}, where $\Omega_{\mathrm o,i}^{aa}=0$.

\begin{equation}
	\begin{aligned}
		\Xi^{abc}
		&=\frac{e^2}{\hbar}\sum_i\left(\frac{\ii\omega\tau}{1+\ii\omega\tau} \bar{\mathfrak{D}}_{\mathrm o,i}^{ab}\partial_cf_{i,0}^{(0)}e^{2\ii\omega t}+\c\right)\\
		&+\frac{e^2}{\hbar}\sum_i\left(\frac{\ii\omega\tau}{1-\ii\omega\tau} \bar{\mathfrak{D}}_{\mathrm o,i}^{ab}\partial_cf_{i,0}^{(0)}+\c\right)
		\label{eq6}
	\end{aligned}
\end{equation}

\begin{figure}[!tbp]
	\centering
	\includegraphics[width=\columnwidth]{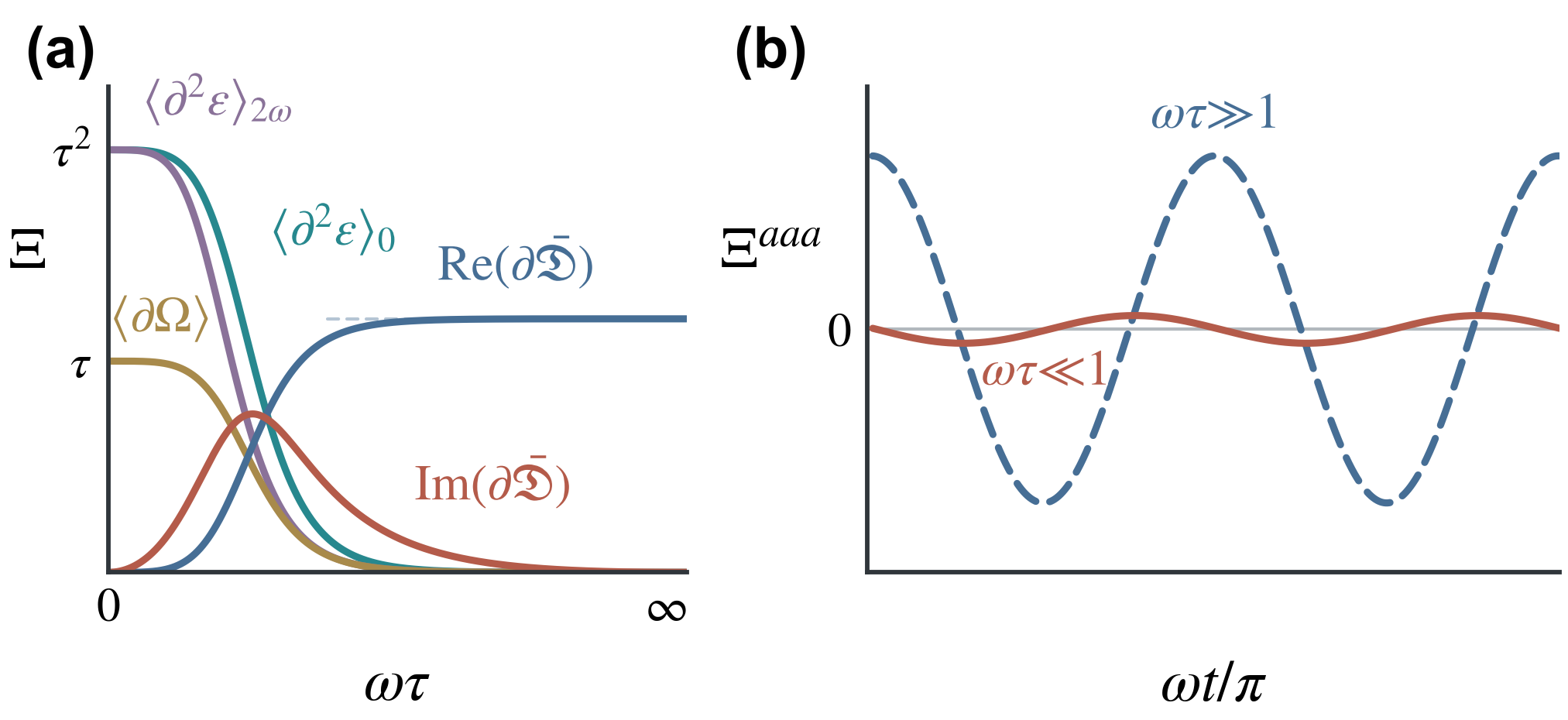}
	\caption{(a) Schematic of nonlinear Drude, BC dipole, and longitudinal band-normalized G-QM dipole contributions under different $\omega\tau$ limits. (b) AC term of the longitudinal quasi-intrinsic response kernel $\Xi^{aaa}$ in Eq.~\ref{eq6}. $\omega\tau=0.08$ for the red line and $50$ for the blue line.}
	\label{fig2}
\end{figure}

Here $\bar{\mathfrak D}_{\mathrm o,i}^{ab}=\sum_{j\ne i}(A_{ij}^aA_{ji}^b+A_{ij}^bA_{ji}^a)/\varepsilon_{ij}$ is the band-normalized QM, and $\bm A_{ij}$ is the Berry connection. The frequency factors in Eq.~\ref{eq6} give a $\tau$-independent response for $\omega\tau\gg1$ and suppress the term to zero for $\omega\tau\ll1$.

The term depending on the scattering will result in the $\tau$-independent response under specific scale relationship~\cite{Xiao2025Intrinsic}, i.e., $\omega\tau\gg1$. Therefore we call this as quasi-intrinsic. Adding the field-induced energy correction and the 2nd-order distribution gives the complete 2nd-order longitudinal intrinsic response kernel $\delta\langle v^a\rangle(t)=\Xi^{aaa}Q^a(\omega)Q^a(\omega)$ in the clean limit (see \suppref{A}):

\begin{equation}
\lim_{\omega\tau\gg1}\Xi^{aaa}
=\frac{e^2}{\hbar}\sum_i\partial_a\bar{\mathfrak D}_{\mathrm o,i}^{aa}f_{i,0}^{(0)}
[2-\cos(2\omega t)]
\label{eq7}
\end{equation}

Fig.~\ref{fig2}(a) compares the frequency dependence of the transport channels. At low frequencies, the nonlinear Drude and BC dipole channels scale as $\tau^2$ and $\tau$, respectively~\cite{SodemannFu2015,MatsyshynSodemann2019,Du2019Disorder}. And the longitudinal transport channel based on the band-normalized QM dipole can be distinguished with the $\omega\tau$ scale. However, when it comes to the clean limit, the band-normalized QM dipole channel arises to the $O(1)$ order and its longitudinal transport form is Eq.~\ref{eq7} shown above. Meanwhile, nonlinear Drude channel scale as $\omega^{-2}$, and BC dipole channel scale as $\omega^{-2}\tau^{-1}$ for DC term and $\omega^{-1}$ for AC term, respectively. What's more, the AC term in the band-normalized QM dipole channel approaches a cosine for $\omega\tau\gg1$ and a weak sine for $\omega\tau\ll1$, as shown in Fig.~\ref{fig2}(b).

%\subsection{Rectification construction}
%\label{sec2.2}
\vspace{3em}

\textit{Rectification construction}---In the 2nd-order response, a stable DC current, i.e., a rectified current, can be obtained through filtering and provides a time-averaged electrical readout of the external field. Such AC-to-DC conversion enables radio-frequency (RF) detection, as demonstrated by room-temperature rectification in BiTeBr~\cite{LuLaw2024}, and can deliver power to a DC load in nonlinear Hall rectifiers~\cite{OnishiFu2024}. To maximize the effectiveness of G-QG, it is crucial to select an appropriate parameter family $\{\bm{Q}_{\mathrm d},\bm{Q}_{\mathrm o},\bm{\theta}_{\mathrm d},\bm{\theta}_{\mathrm o}\}$ corresponding to the transport signal. A significant advantage of G-QG is that the geometric space resulting from parameter extension allows us to obtain the responses of physical quantities to different driving sources. In this context, we consider the intrinsic rectified charge current response generated jointly by the electric field $\bm{E}$ and an arbitrary auxiliary field $Q$, i.e., $\delta\langle v^a\rangle_{DC}=\sum_{b}\Xi^{ab}E^b(\omega)Q(\omega)$.

Specifically, we evaluate the intrinsic contribution in $|\varepsilon_{ij}|\gg\hbar\omega\gg\hbar\gamma$ for $\mathcal H=\mathcal H_0+e\bm E(t)\cdot\bm r+Q(t)q$ with two spatially uniform mono-harmonic fields with the same frequency. Applying the same perturbative expansion gives Eq.~\ref{eq8}, with two transport channels (see \suppref{A}). The band-normalized G-QM dipole $\langle\partial\bar{\mathfrak D}\rangle$ combines the correction to the BC along with the quasi-intrinsic contribution. The $\langle AAq/\varepsilon\rangle$ channel comes from the electric field correction to the G-BC.

\begin{widetext}
\begin{equation}
	\begin{aligned}
		\delta\langle v^a\rangle_{DC}=&\frac{2e}{\hbar}\sum_{bi}\Biggl[{\partial_a\bar{\mathfrak{D}}_i^{b}}
		+\Biggl(\sum_{j\ne i}\frac{\ii A_{ji}^b}{\varepsilon_{ij}}\Bigl[\sum_{k\ne i,j}(A_{ik}^aq_{kj}-q_{ik}A_{kj}^a)+(q_{jj}-q_{ii})A_{ij}^a\Bigr]+\c\Biggr)\Biggr]f_{i,0}^{(0)}E^bQ\\
		j^a_{DC}=&-e\int{\rm{d}}\bm{k}\delta\langle v^a\rangle_{DC}=-e\left[\Xi^{aa} E^aQ+\Xi^{ab} E^bQ\right]
	\end{aligned}
	\label{eq8}
\end{equation}
\end{widetext}

These two channels exhibit rich behavior under different system symmetries. We consider a 2D system having periodicity only in the $x$-$y$ plane. We discuss the symmetry constraints on the rectified current in two typical cases. In the 2nd case, $Q$ is an external Zeeman field and $q=g\mu_B\sigma_a$. The 2nd block of Table~\ref{table2} presents these results in detail. Since the position operator $z$ along the $z$-axis can be well defined in a 2D system, we also discuss the case of a polarization field $Q=eE^z$. In this case, the system must possess a nontrivial internal degree of freedom along the $z$-axis (such as an AB bilayer) to ensure finite transport; electric control of layer transport has been demonstrated or proposed in such systems~\cite{Gao2021LayerHall,Cui2025ElectricHall}. In a multilayer system, the polarization field couples to the layer dipole, making the in-plane response sensitive to layer polarization.

\begin{table*}[t]
	\centering
	\caption{Transport channels $\langle\partial\bar{\mathfrak{D}}\rangle$ and $\langle AAq/\varepsilon\rangle$ under time reversal $\mathcal{T}$, parity $\mathcal{P}$, $\mathcal{PT}$, and representative spatial symmetries. The electric drive $E^b$ and the charge current $\langle v^a\rangle$ are always in the plane. The upper block treats an out-of-plane polarization field, and the lower block treats the in-plane Zeeman vertex $q=\sigma_x$. Here, $C_n$ denotes an $n$-fold rotation about the $z$ axis, $m_a$ denotes mirror symmetry, and $\mathcal{S}_n$ denotes an $n$-fold rotoinversion about the $z$ axis. The symbol $\varnothing_{ab}$ means that the transport component $\langle v^a\rangle\propto E^bQ$ is forbidden by symmetry.}
	\label{table2}
	\small
	\begin{tblr}{
			width = \linewidth,
			colspec = {*{19}{X[-1,c,m]}},
			colsep = 1pt, rowsep = 0pt, stretch = 1.3,
			rulesep = \dimexpr\doublerulesep-\arrayrulewidth\relax,
			hline{1,Z} = {1}{-}{\arrayrulewidth},
			hline{1,Z} = {2}{-}{\arrayrulewidth},
			hline{2,4} = {\arrayrulewidth},
		}
		\SetCell[c=2]{c} transport channels &&$\mathcal{P}$&$\mathcal{T}$&$\mathcal{PT}$&$C_2$&$C_3$&$C_4$&$C_6$&$m_x$&$m_y$&$m_z$&$\mathcal{S}_3$&$\mathcal{S}_4$&$\mathcal{S}_6$&$C_2\mathcal{T}$&$C_3\mathcal{T}$&$C_4\mathcal{T}$&$C_6\mathcal{T}$  \\
		
		{$Q\sim z$-axis}&$\langle\partial\bar{\mathfrak{D}}\rangle$
		&$\varnothing$&$\varnothing$& & & & & &$\varnothing_{xy,yx}$&$\varnothing_{xy,yx}$&$\varnothing$&$\varnothing$& &$\varnothing$&$\varnothing$&$\varnothing$& &$\varnothing$\\
		$q=z$&$\langle AAq/\varepsilon\rangle$
		&$\varnothing$&$\varnothing$& & & & & &$\varnothing_{xy,yx}$&$\varnothing_{xy,yx}$&$\varnothing$&$\varnothing$& &$\varnothing$&$\varnothing$&$\varnothing$& &$\varnothing$\\
		{$Q\sim x$-axis}&$\langle\partial\bar{\mathfrak{D}}\rangle$
		&& & &$\varnothing$& &$\varnothing$&$\varnothing$&$\varnothing_{xy,yx}$&$\varnothing_{xx,yy}$&$\varnothing$& &$\varnothing$&$\varnothing$&$\varnothing$& &$\varnothing$&$\varnothing$\\
		$q=\sigma_x$&$\langle AAq/\varepsilon\rangle$
		&& & &$\varnothing$& &$\varnothing$&$\varnothing$&$\varnothing_{xy,yx}$&$\varnothing_{xx,yy}$&$\varnothing$& &$\varnothing$&$\varnothing$&$\varnothing$& &$\varnothing$&$\varnothing$\\
	\end{tblr}
\end{table*}

For a polarization field, since $\bm{E}E^z$ remains even under both $\mathcal{P}$ and $\mathcal{T}$, all channels in a system preserving both $\mathcal{P}$ and $\mathcal{T}$ symmetries are forbidden.
At the same time, $\bm{E}\bm{B}$ is allowed. This point is quite important for the subsequent investigation of the magnetic symmetry of materials in Sec.~\ref{sec3}.
A similar phenomenon occurs with in-plane mirror symmetry $m_{x/y}$. When $a$ and $b$ differ, the Hall response (transverse response) causes the parity of $\bm{j}_{DC}$ to always be opposite to that of $\bm{E}E^z$, thereby forbidding all $\Xi^{a\neq b}$ for the polarization field. The transport behavior differs when $\bm{B}$ is along the $x$-axis: $B^x$ is even under $m_x$ and odd under $m_y$, so $m_x$ forbids only $\Xi^{a\neq b}$ while $m_y$ forbids $\Xi^{aa}$.

\section{Rectification-based detection}
\label{sec3}

The expanded parameter space of G-QG allows the resulting transport signals to reflect richer physical properties of the system. Sec.~\ref{sec2} shows that the rectified current induced by $\bm{E}\bm{B}$ can effectively detect symmetry in magnetic systems; we first demonstrate this application in multi-wave AM systems that have garnered significant attention in recent years. We further demonstrate the effective use of rectification to detect magnetic symmetry and evaluate the spin/orbital magnetization in symmetry-protected Weyl semimetals.

\begin{figure*}[t]
\centering
\includegraphics[width=\textwidth]{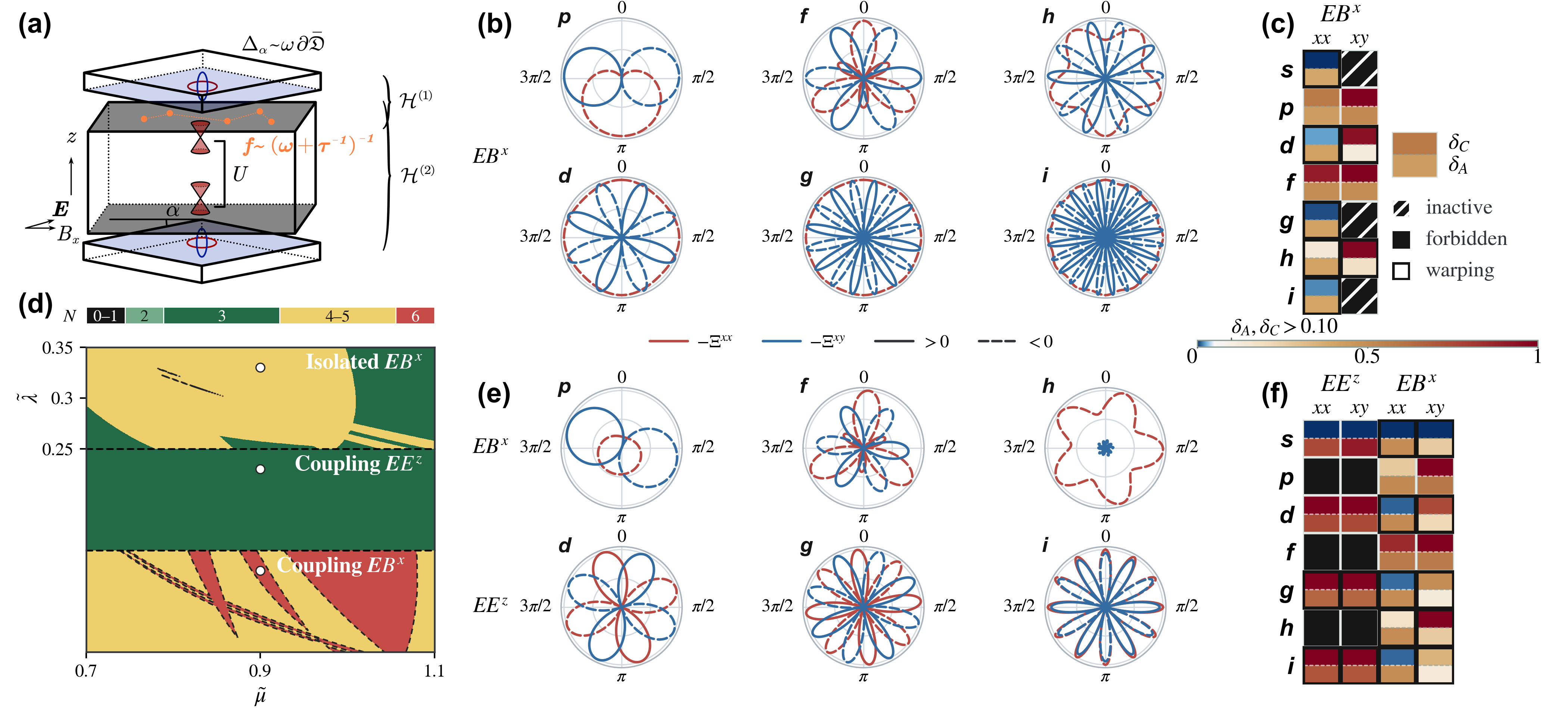}
\caption{Auxiliary field selection of heterostructure rectification.
(a) Isolated heterostructure and coupled heterostructures.
(b)-(c) Isolated $\bm{E}B^x$ angular spectra and resolutions.
(d) Number $N$ of AM orders satisfying the resolution criteria as Fermi energy and warping vary.
(e)-(f) Coupled $\bm{E}B^x$ and $\bm{E}E^z$ angular spectra and resolutions.
Red and blue denote $-\Xi^{xx}$ and $-\Xi^{xy}$; the polar radii are normalized magnitudes, with solid branches for positive values and dashed branches for negative values. $\delta_A$ and $\delta_C$ are the magnitude parameter and contrast parameter, respectively; inactive marks a magnitude below $0.5\,\mathrm{nS}$, forbidden denotes a symmetry prohibition, and warping denotes a channel requiring $\lambda\ne0$.
In (d), $\tilde\mu=\mu/E_{\mathrm{ref}}$ and $\tilde\lambda=\lambda k_{\mathrm{ref}}^3/E_{\mathrm{ref}}$, with $E_{\mathrm{ref}}=0.25\,\mathrm{eV}$.
The white point is $(\tilde\mu,\tilde\lambda)=(0.90,0.33)$.
See \suppref{C} for details.}
\label{fig3}
\end{figure*}

According to Table~\ref{table2}, the $C_n\mathcal{T}$ magnetic order present in most AM materials results in a vanishing transport signal. To enable effective observation, we model heterostructures combining 2D AM layered materials with TIs and calculate angular spectra of interfacial transport at different crystalline angles to determine the symmetry of the magnetic order. As shown in Fig.~\ref{fig3}(a), an isolated multi-wave AM/TI heterostructure interface can be described by the following Hamiltonian:

\begin{equation}
\mathcal{H}_0^{(1)}=\xi^\dagger\Bigl(\mathcal{H}_{\mathrm{TI}}+\Delta_\alpha\sigma_z+\frac{\hbar^2\bm{k}^2}{2m}{\rm{id}}_{2\times2}\Bigr)\xi
\label{eq9}
\end{equation}

The TI surface Hamiltonian $\mathcal{H}_{\mathrm{TI}}$ combines Rashba spin-orbit coupling (SOC) and the warping term~\cite{Fu2009,Chen2009Science} as $\mathcal{H}_{\mathrm{TI}}=\hbar v_f(k_x\sigma_y-k_y\sigma_x)+\lambda(k_+^3+k_-^3)\sigma_z/2$. The term $\Delta_\alpha\sigma_z$ represents the magnetic order. Here $k_{\pm}=k_x\pm \ii k_y$, $\xi^\dagger=(c_{+}^\dagger,c_{-}^\dagger)$ is the electron creation spinor, and $+/-$ label spin. The TI surface and the hexagonal warping axes remain fixed as the crystalline angle varies; only $\Delta_\alpha$ is evaluated in the rotated magnetic frame through $\bm p=R(-\alpha)\bm k$ using an $SO(2)$ rotation. The Pauli matrices are denoted by $\bm{\sigma}$. We choose an in-plane electric field $\bm{E}$ and the in-plane auxiliary field $B^x$ as the driving fields. Both fields are mono-harmonic, and the auxiliary field is a Zeeman field coupled to the spin component $\sigma_x$.

The ${\rm{cos}}$-type $\Delta_\alpha$ follows from the real 2D angular harmonics, $\operatorname{Re}(p_x+\ii p_y)^\ell=p^\ell\cos[\ell(\varphi-\alpha)]$, where $p=|\bm p|$, $\varphi$ is the relative angle, and $\ell=0,\ldots,6$ labels $s$ through $i$ waves (see \suppref{C}). For different $\Delta_\alpha$, typical experimental examples including $d$-wave order at the surface of KV$_2$Se$_2$O~\cite{Wang2026KV2Se2O} and $g$-wave order in MnTe~\cite{Lee2024MnTe,Krempasky2024MnTe} and three-dimensional bulk CrSb~\cite{Long2026CrSb}. Under $\mathcal{P}$, the harmonics satisfy $\mathcal{P}^{-1}\Delta_{\alpha,\bm{k}}\mathcal{P}=(-1)^\ell\Delta_{\alpha,\bm{k}}$, i.e., the parity of the angular momentum equals the spatial parity. Meanwhile, the $\Delta_\alpha$ obeys the rotation relation $\Delta_{\alpha+\pi/\ell,\bm{k}} = -\Delta_{\alpha,\bm{k}}$ and the periodicity relation $\Delta_{\alpha+2\pi/\ell,\bm{k}} = \Delta_{\alpha,\bm{k}}$. The Rashba SOC term on the TI surface always preserves $\mathcal{T}$ symmetry, and the warping term also preserves this symmetry. Therefore, the $\mathcal{T}$ parity of the entire system depends only on the AM order. It can be shown that $\mathcal{T}^{-1}\Delta_{\alpha,\bm{k}}\sigma_z \mathcal{T}= (-1)^{\ell+1}\Delta_{\alpha,\bm{k}}\sigma_z$, i.e., the parity of $\Delta_{\alpha,\bm{k}}$ under the $\mathcal{T}$ operation is opposite to that of the angular momentum. From this analysis, we can conclude that the parity of the $C_n\mathcal{T}$ operation is consistent with that of the angular momentum $\ell$, with $d/g/i$ even and $p/f/h$ odd.

For even orders, the magnetic order reverses under $\mathcal{T}$, which means that $\mathcal{T}$ is equivalent to a crystalline rotation of $\pi/\ell$, so $\Xi^{ab}_{\alpha+\pi/\ell}=\Xi^{ab}_\alpha$. For odd orders, similar reasoning gives periodicity as the only available relation, i.e., $\Xi^{ab}_{\alpha+2\pi/\ell}=\Xi^{ab}_\alpha$.
Performing a Fourier transform on the angle-dependent response kernel $\Xi^{ab}_\alpha$ yields $\Xi^{ab}_\alpha=\sum_mc_m^{ab}e^{\ii m\alpha}$. Due to periodicity, even-order waves satisfy $m=\ell2\mathbb{Z}$, while odd-order waves satisfy $m=\ell\mathbb{Z}$. The term $e^{\ii m\alpha}$ has $C_m$ rotational symmetry. Therefore, the resulting angular spectra are expected to exhibit distinct rotational fingerprints. The corresponding results in Fig.~\ref{fig3}(b) show that the odd-order $p/f/h$ waves each exhibit a distinct leading $C_{1/3/5}$ rotational symmetry, while the even-order $d/g/i$ waves exhibit $C_{4/8/12}$ rotational symmetries.

The Rashba SOC and the warping term also satisfy mirror symmetry $m_x$. Considering the $m_x$ transformation of the AM order, we obtain $m_x^{-1}\mathcal{H}_{0\alpha,k_x,k_y}^{(1)}m_x=\mathcal{H}_{0-\alpha, -k_x,k_y}^{(1)}\allowbreak{}-\bigl[1+(-1)^\ell\bigr]\xi^\dagger\Delta_{\alpha}\sigma_z\xi$. Since the axial vector $B^x$ does not reverse under $m_x$, we can conclude that all response kernels satisfy $\Xi_\alpha^{xx}=\Xi_{-\alpha}^{xx}$ and $\Xi_\alpha^{xy}=-\Xi_{-\alpha}^{xy}$. Combining these relations with the periodicity of $\Xi^{ab}_\alpha$ for different angular momenta $\ell$ gives $\Xi^{xy}_{\alpha=j\pi/\ell}=0$ for odd orders and $\Xi^{xy}_{\alpha=j\pi/(2\ell)}=0$ for even orders. The distinct nodal properties of the transverse response, compared with those of the longitudinal response, imply a higher theoretical angular spectral resolution.

By statistically analyzing the transport signals at different crystalline angles, we can define two angular spectral resolution parameters for each AM order: the magnitude parameter $\delta_A$ and the contrast parameter $\delta_C$. The calculated values of ${\delta_C,\delta_A}$ for the isolated heterostructure interface $\mathcal{H}_0^{(1)}$ are shown in Fig.~\ref{fig3}(c).

Angular spectral resolution requires both a finite signal and variation with orientation. The magnitude parameter $\delta_A$ places the root-mean-square (RMS) conductance on a logarithmic scale, while the contrast parameter $\delta_C$ measures the angular variation relative to that magnitude. We count an AM order as resolved when either its longitudinal or its transverse component satisfies both $\delta_A>0.10$ and $\delta_C>0.10$. With the definitions in \suppref{C}, the magnitude boundary is $1.26\,\mathrm{nS}$, and the contrast criterion at that boundary requires an angular standard deviation of $0.14\,\mathrm{nS}$. A $10\,\mathrm{mV}$ reference voltage converts these values to $12.6\,\mathrm{pA}$ and $1.4\,\mathrm{pA}$. The joint criterion therefore resolves magnitude and angular contrast in the calculated spectra. Sub-pA ratchet-current measurements and polarization-dependent nA TI photocurrents provide experimental comparisons for these current scales~\cite{Khrapai2006Ratchet,McIver2012Photocurrent}; the drive and sample conditions of the estimates are specified in \suppref{C}. Fig.~\ref{fig3}(d) also demonstrates the effects of Fermi energy and warping magnitude on angular spectral resolution; for an isolated heterostructure, the $g$- and $i$-wave orders are difficult to resolve over most of the scanned region. Coupling redistributes the response between its angular harmonics and orientation-independent background. At the reference point, the isolated $\bm E B^x$ spectra resolve $p$, $d$, $f$, and $h$, while the coupled $\bm E B^x$ spectra resolve all six orders and the $\bm E E^z$ spectra resolve $d/g/i$. The chosen Fermi energy window lies in the range reported for doped Bi$_2$Te$_3$ surface states~\cite{Chen2009Science}. And the scanned warping coefficients include those reported for Bi$_2$Te$_3$ and Bi$_2$Se$_2$Te~\cite{Fu2009,MunizCano2023NanoLett}. At the marked reference point, the coupled $\bm{E}B^x$ channels give currents with a minimum RMS magnitude of $15.7\,\mathrm{pA}$ and the allowed $\bm{E}E^z$ channels give $2.11$--$5.24\,\mathrm{nA}$ for the $10\,\mathrm{mV}$ reference voltage. These reference signals can be compared with sensitive electrical and angular harmonic measurements~\cite{Khrapai2006Ratchet,McIver2012Photocurrent,He2019}.

The black warping frames mark a rotational selection rule. At zero warping, the Rashba background is covariant under continuous in-plane rotations $SO(2)$. According to the group theory, the in-plane indices of response kernel $\Xi^{ab}_{\alpha}$ can only have the $\sin\alpha$, $\cos\alpha$, $\sin3\alpha$, $\cos3\alpha$ components. This means only $\ell=1,3$, i.e., $p$- and $f$-wave responses are satisfied. For $d$, $g$, $h$, and $i$, only finite warping can supply the finite response kernel used to probe the relative magnetic orders~\cite{Fu2009,Ouyang2026}.

\begin{table}[t!]
	
	\centering
	\caption{Non-Abelian correspondence. \hfill}
	\label{table3}
	\small
	\begin{tblr}{
			width = \linewidth,
			colspec = {X[-1,l,m] X[-1,r,m]},
			colsep = 2pt, rowsep = 0pt, stretch = 1.3,
			rulesep = \dimexpr\doublerulesep-\arrayrulewidth\relax,
			hline{1,Z} = {1}{-}{\arrayrulewidth},
			hline{1,Z} = {2}{-}{\arrayrulewidth},
			hline{2} = {\arrayrulewidth},
		}
		Abelian & Non-Abelian \\
		$|i\rangle$ & $\bm U_I=(|u_{I1}\rangle,|u_{I2}\rangle)$ \\
		$|i\rangle\langle i|$ & $\bm P_I=\bm U_I\bm U_I^\dagger$ \\
		$\varepsilon_i$ & $\mathcal H_I=\bm U_I^\dagger\mathcal H_0\bm U_I$ \\
		$f_i$ & $\bm f_I$ \\
		$q_{ii}$ & $\bm q_I=\bm U_I^\dagger q\bm U_I$ \\
		$T_{\mathrm{od},i}^{ab}$ & $\bm T_{\mathrm{od},I}^{ab}$ \\
		$\partial_a f_i$ & $\mathcal{D}_a\bm{f}_I=\partial_a\bm f_I-\ii[\bm A_I^a,\bm f_I]$ \\
		$f_iq_{ii}$ & $\operatorname{Tr}(\bm f_I\bm q_I)$ \\
	\end{tblr}
\end{table}

\begin{figure}[!t]
\centering
\includegraphics[width=\columnwidth]{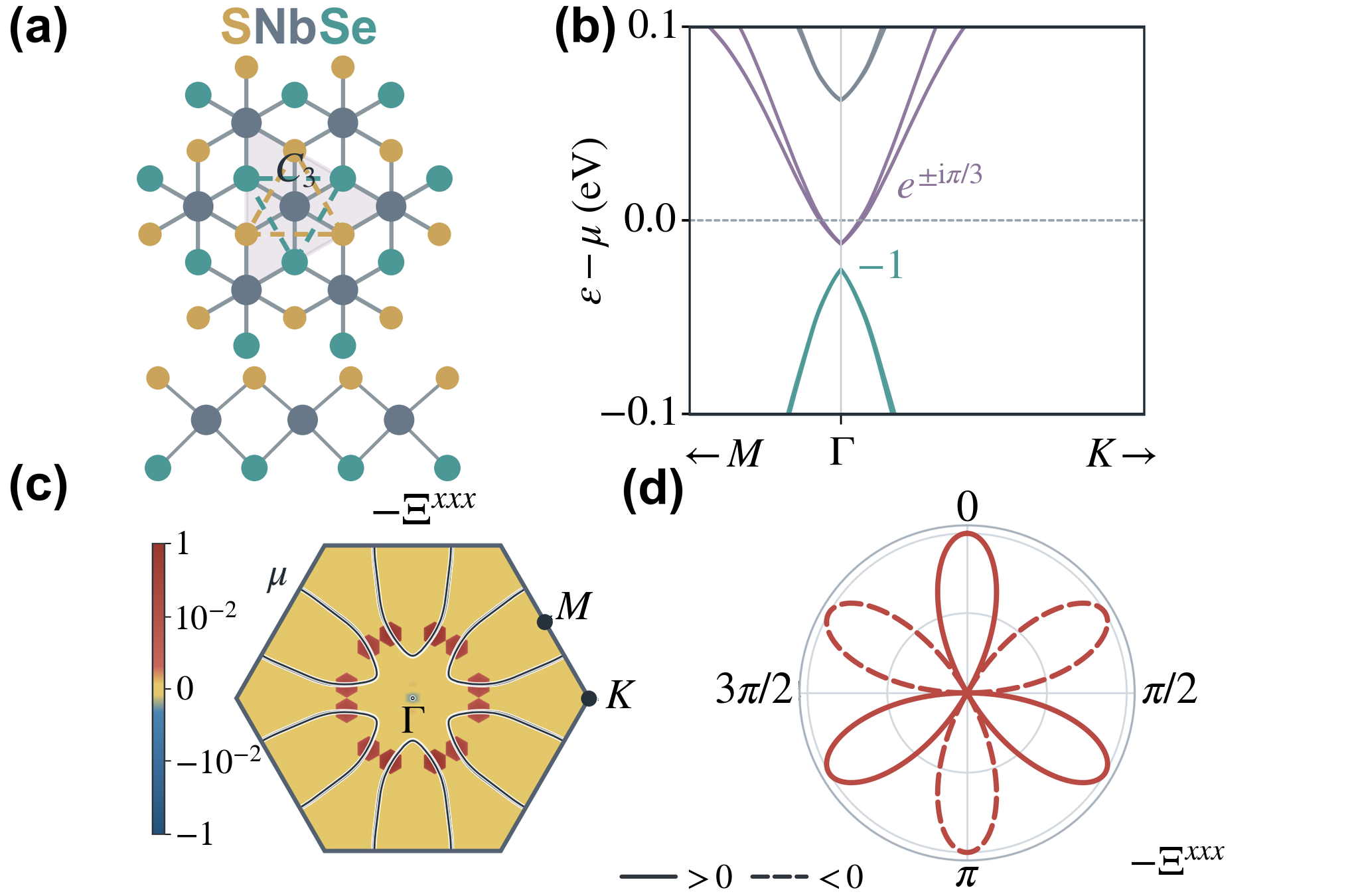}
\caption{SNbSe.
(a) Janus structure.
(b) Bands near $\Gamma$, with labels indicating the $C_3$ eigenvalues.
(c) Momentum-space distribution of the response kernel. The black curves mark the Fermi surface, and the hexagonal boundary outlines the first Brillouin zone.
(d) Response kernel for parallel $E^x$ and $B^x$, evaluated in the 64-band subspace model at the calculated Fermi energy and $10\,\mathrm K$.
Here $\alpha$ is the crystalline angle.
The polar radii are normalized magnitudes of $-\Xi^{xxx}$, with solid branches for positive values and dashed branches for negative values.}
\label{fig4}
\end{figure}

Crystalline symmetry also produces angular spectra in a nonmagnetic system.
Janus SNbSe consists of inequivalent S and Se planes on opposite sides of the Nb plane.
The asymmetry breaks the out-of-plane mirror symmetry while retaining the threefold in-plane rotational symmetry $C_3$; metallic Janus SNbSe layers have been synthesized~\cite{Wu2025SNbSe}.
Our DFT results show two nonhybridized band doublets at $\Gamma$ near the Fermi energy, separated by $13.3\,\mathrm{meV}$, as shown in Fig.~\ref{fig4}(b). The two doublets belong to different $C_3$ rotation sectors, with eigenvalues $-1$ and $e^{\pm\ii\pi/3}$. 
The rotation eigenvalues select the virtual hopping around these states. An in-plane spin component $\bm S^x\pm\ii \bm S^y$ carries the $C_3$ phase $e^{\pm2\pi\ii/3}$ and mixes two states when their rotation-eigenvalue ratio has the same phase. The $-1$ and $e^{\pm\ii\pi/3}$ bands satisfy this condition. The $C_3$ eigenvalues of the two doublets near the Fermi surface are labeled in Fig.~\ref{fig4}(b), indicating that the in-plane inter-doublet components are finite, while the corresponding out-of-plane component is suppressed. The $13.3\,\mathrm{meV}$ separation also favors mixing in the $\Gamma$ region and accounts for the concentrated momentum-space distribution of the response kernel in Fig.~\ref{fig4}(c). In the fixed two-state block decomposition of the 64-band response, bands 33--36 contribute more than $99\%$ of the longitudinal response.

In SNbSe, SOC permits spin splitting away from $\Gamma$. A non-Abelian framework is needed to treat the band structure and accurately describe this system with quasi-degenerate bands. We retain each pair as a 2D subspace $I$, with frame $\bm U_I=(|u_{I1}\rangle,|u_{I2}\rangle)$, projector $\bm P_I=\bm U_I\bm U_I^\dagger$, and occupation block $\bm f_I$.

\begin{equation}
\partial_t\bm f-\frac{1}{2\hbar}\sum_aQ^a\widetilde{\mathcal D}_a\bm f+\frac{\ii}{\hbar}[\mathcal H,\bm f]=\gamma(\bm f^{(0)}-\bm f)
\label{eq10}
\end{equation}

The equilibrium occupation block $\bm f_I^{(0)}$ is the Fermi matrix of the subspace Hamiltonian including the energy correction, evaluated at the same $\mu$ and $k_BT$ as in Sec.~\ref{sec2}. The matrix distribution is expanded by total field order, with its recurrence given in \suppref{B}.

Here $\widetilde{\mathcal D}_a\bm f=\sum_b\{\partial_{\R^b}\bm q^a,\mathcal D_b\bm f\}$, and $\mathcal D_a\bm f=\partial_a\bm f-\ii[\bm A^a,\bm f]$ is the covariant derivative, with $\bm A_{IJ}^a=\ii\bm U_I^\dagger\partial_a\bm U_J$. As in Sec.~\ref{sec2}, we still assume spatially uniform $\bm Q$. For the G-QGT, the frame also inherits the generator dependence $\tilde{\bm U}_I=e^{\ii\bm\theta_{\mathrm o}\cdot\bm q_{\mathrm o}}\bm U_I$ from Eq.~\eqref{eq2}, with $\tilde{\bm P}_I=\tilde{\bm U}_I\tilde{\bm U}_I^\dagger$. The non-Abelian G-QGT has the projected form:

\begin{equation}
\bm T_{\mathrm{od},I}^{ab}
=\hbar\partial_{\theta_{\mathrm o}^a}\tilde{\bm U}_I^\dagger
({\rm{id}}-\tilde{\bm P}_I)\partial_{Q_{\mathrm d}^b}\tilde{\bm U}_I
\label{eq11}
\end{equation}

Naturally, we can define the corresponding non-Abelian G-BC and G-QM as $\bm \Omega_{\mathrm{od},I}^{ab}
=\ii(\bm T_{\mathrm{od},I}^{ab}-\bm T_{\mathrm{od},I}^{ab\dagger})$ and $\bm{\mathfrak{D}}_{\mathrm{od},I}^{ab}
=(\bm T_{\mathrm{od},I}^{ab}+\bm T_{\mathrm{od},I}^{ab\dagger})/2$, respectively. These Hermitian components are gauge-invariant and can recover the relations in Eq.~\eqref{eq3} for an isolated band. Table~\ref{table3} gives the correspondence; see \suppref{B} for details.

The SNbSe calculation retains 64 bands spanning about $-55.7$ to $10.8\,\mathrm{eV}$ relative to the Fermi energy. Both channels are evaluated in 32 two-state subspace blocks using Eq.~\ref{eq10}. $C_3$ symmetry restricts the in-plane $\bm{E}\bm{B}$ response kernel to the 3rd angular harmonic. For parallel $E^x$ and $B^x$, the response kernel is $\Xi^{xxx}_\alpha=\Xi^{xxx}_0\cos3\alpha-\Xi^{yxx}_0\sin3\alpha$, with $\Xi^{xxx}_{\alpha+\pi}=-\Xi^{xxx}_\alpha$. The calculated pattern in Fig.~\ref{fig4}(d) follows this analysis and has a maximum response kernel magnitude of $5.84\times10^{-4}\,\mathrm{mA/(V\,T)}$. Sensitive current measurements and angular harmonic transport in SOC surface systems provide precedents for such electrical measurement~\cite{Khrapai2006Ratchet,He2019,McIver2012Photocurrent}.

The DFT results also reveal a potential issue: $\bm{E}\bm{B}$ rectification alone cannot distinguish whether the symmetry arises from crystalline symmetry, SOC symmetry, or magnetic order. Under $\mathcal{T}$, $\bm{E}\bm{B}$ and the current $\bm{j}$ transform in exactly the same way, which prevents us from determining whether $\mathcal{T}$ breaking has occurred. Such symmetry breaking is one of the most typical indicators of magnetism.
A natural solution is to use the flexibility of the G-QG extension of the parameter space to introduce a polarization field $E^z$ and achieve $\bm{E}E^z$ rectification. Specifically, we examine the couplings $U$ between the upper and lower layers of the previously isolated heterostructure, as shown in Fig.~\ref{fig3}(a). \mbox{The Hamiltonian reads:}

\begin{equation}
\begin{aligned}
\mathcal{H}_0^{(2)}={}&\xi^\dagger
\begin{pmatrix}
\mathcal{H}_A^{(1)}+V\sigma_0 & U\\
U^\dagger & \mathcal{H}_B^{(1)}-V\sigma_0
\end{pmatrix}\xi
\end{aligned}
\label{eq12}
\end{equation}

Here, $\xi^\dagger=(c^\dagger_{A+},c^\dagger_{A-},c^\dagger_{B+},c^\dagger_{B-})$, where A (upper) and B (lower) label the interfaces and $+/-$ label spin. The diagonal Hamiltonian $\mathcal{H}_{A/B}^{(1)}=\pm(\mathcal{H}_{\mathrm{TI}}+\Delta_\alpha\sigma_z)+{\hbar^2\bm{k}^2}/(2m)\cdot{\rm{id}}_{2\times2}$ denotes intra-interface interaction. The upper and lower signs correspond to A and B, respectively. And $U=t_1\sigma_0-\ii t_2\sigma_z$ represents the inter-interface coupling with the real couplings $t_1$ and $t_2$ hybridizing the interfaces. $V$ biases the interface weights. The Pauli matrices $\bm\tau$ act in the interface subspace. Essentially, $\bm{E}E^z$ rectification produces an effect intuitively opposite to that of $\bm{E}\bm{B}$ rectification. For example, in the $\bm{E}B^x$ response, both channels are even under $\mathcal{T}$; this also implies that, under the $\bm{E}E^z$ drive, all transport channels have opposite values at $\bm{k}$ and $-\bm{k}$. A direct consequence is that, for AM orders for which $\mathcal{H}_0^{(2)}$ preserves $\mathcal{T}$ symmetry, i.e., orders for which $\ell$ is odd, $\Xi^{ab}_\alpha=0$. As illustrated in Fig.~\ref{fig3}(f), the transport signals for $p/f/h$ are “forbidden” under $\bm{E}E^z$ rectification. For even orders such as $d/g/i$, we have $\mathcal{T}^{-1}\Delta_\alpha\tau_z\sigma_z\mathcal{T}=(-1)^{\ell+1}\Delta_\alpha\tau_z\sigma_z=\Delta_{\alpha+\pi/\ell}\tau_z\sigma_z$. This shows that $\mathcal{T}$ is equivalent to the crystalline rotation $\pi/\ell$, leading to $-\Xi^{ab}_\alpha=\Xi^{ab}_{\alpha+\pi/\ell}$.
By repeating the Fourier transform procedure, one can obtain $m=\ell(2\mathbb{Z}+1)$.
Based on these results, we can expect $d/g/i$ to exhibit leading $C_{2/4/6}$ rotational symmetries, respectively. This agrees well with Fig.~\ref{fig3}(e). The numerical results also show that $\bm{E}B^x$ provides higher angular spectral resolution for odd-order spectra. The coupled $\bm{E}B^x$ spectra resolve all six orders at the reference point, while $\bm{E}E^z$ detects even orders.

\begin{table}[tb]
\centering
\caption{$C_m$ fingerprints for the angular spectra of different orders.}
\label{table4}
\small
\begin{tblr}{
  width = \linewidth,
  colspec = {*{4}{X[-1,c,m]}},
  colsep = 2pt, rowsep = 0pt, stretch = 1.3,
  rulesep = \dimexpr\doublerulesep-\arrayrulewidth\relax,
  hline{1,Z} = {1}{-}{\arrayrulewidth},
  hline{1,Z} = {2}{-}{\arrayrulewidth},
  hline{2} = {\arrayrulewidth},
}
Order&$\ell$&$\bm{E}B^x:C_m\sim\ell\cdot$&$\bm{E}E^z:C_m\sim\ell\cdot$\\

$p$&1&$\mathbb{Z}$&$\varnothing$\\
$d$&2&$2\mathbb{Z}$&$2\mathbb{Z}+1$\\
$f$&3&$\mathbb{Z}$&$\varnothing$\\
$g$&4&$2\mathbb{Z}$&$2\mathbb{Z}+1$\\
$h$&5&$\mathbb{Z}$&$\varnothing$\\
$i$&6&$2\mathbb{Z}$&$2\mathbb{Z}+1$\\
\end{tblr}
\end{table}

%\subsection{Weyl semimetal}
%\label{sec3.1}
\vspace{3em}

\textit{Weyl semimetal}---The transport of Weyl semimetals to electric and magnetic fields provides an important probe of their band topology and quantum geometry~\cite{Kuroda2017Mn3Sn}. Previous studies relating to the transport in Weyl semimetal focuses on either extrinsic transport having longitudinal contribution~\cite{SonSpivak2013,Zhang2016LinearMagnetoconductivity} or the intrinsic transverse responses induced by the BC~\cite{ZyuzinBurkov2012}. Both of them have close relationship with the chiral anomaly~\cite{Mottola2024Axions}. However, a full description of intrinsic transport also requires accounting for the longitudinal contribution associated with the band-normalized QM dipole. This contribution depends on microscopic QG and is not fixed by the chiral anomaly alone. In comparison, our rectification construction shows that the $\bm E\bm B$ response contains both longitudinal and transverse contributions. In relevant systems, this rectification construction can probe magnetic symmetry and evaluate spin and orbital magnetization contributions. 

Specifically, A 2D double-valued representation of the magnetic little co-group can protect a Weyl node in a chiral antiferromagnet (AFM)~\cite{Gao2023Heesch}. For the magnetic point group $32$, the rotations $C_3$ and $C_{2x}$ protect the crossing. We consider the Hamiltonian

\begin{equation}
\mathcal H_0=\xi^\dagger\Bigl[\mathcal{H}_\ell+\lambda_2\mathcal{H}_2+\lambda_3\mathcal{H}_3\Bigr]\xi
\label{eq13}
\end{equation}

\begin{figure}[t!]
	\centering
	\includegraphics[width=\columnwidth]{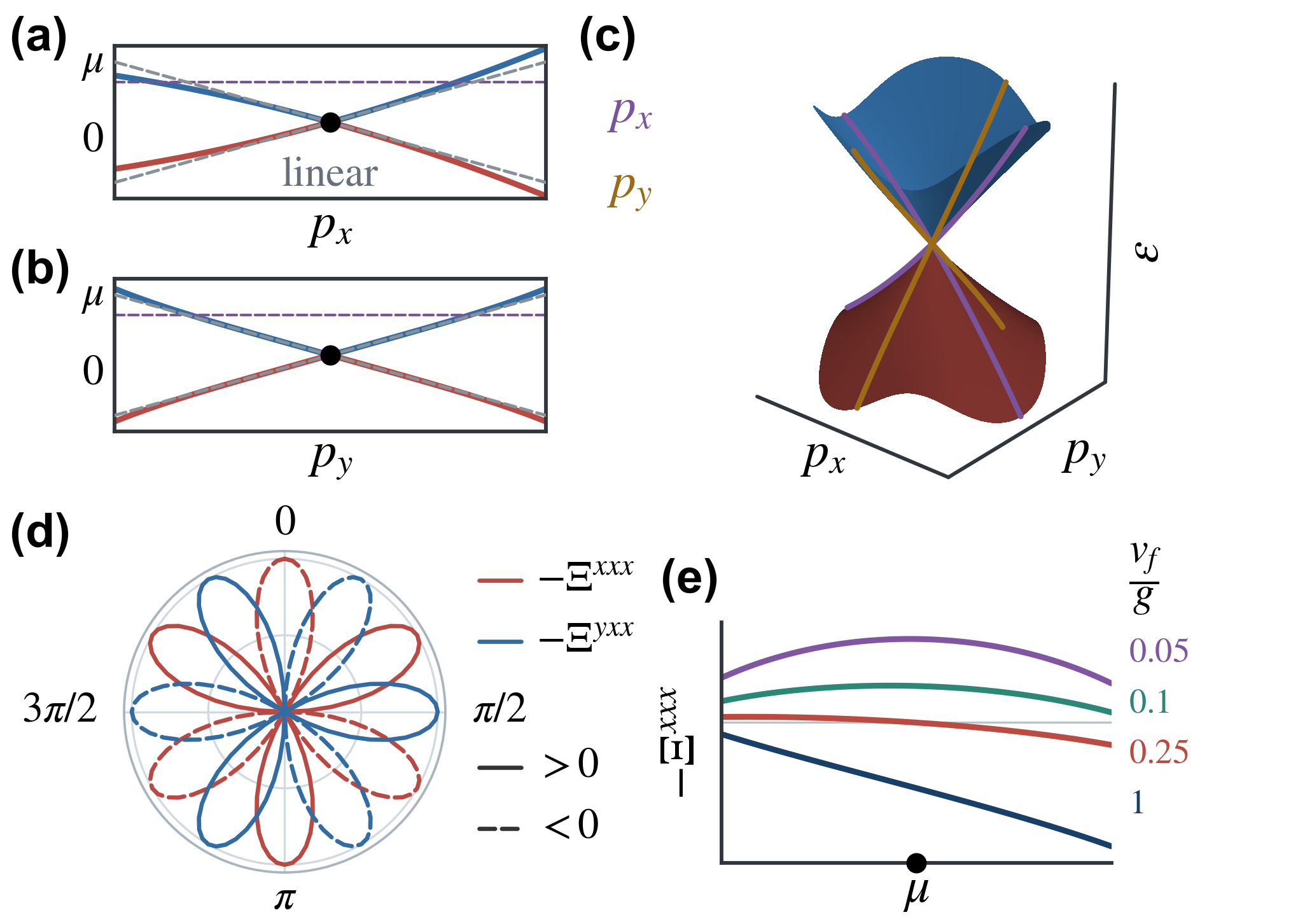}
	\caption{(a)-(b) Bands along the $p_x$ and $p_y$ directions through the Weyl node at $\alpha=0$. Gray dashed curves show the corresponding linear dispersions; dashed horizontal lines mark the Fermi energy $\mu$. Black dots mark the node.
		(c) Cone at $p_z=0$, with the purple $p_x$ and ochre $p_y$ cuts corresponding to (a) and (b), respectively.
		(d) Total longitudinal $-\Xi^{xxx}$ (red) and transverse $-\Xi^{yxx}$ (blue) response kernels, including spin and orbital contributions. The polar radii are normalized magnitudes. Solid and dashed curves denote positive and negative values, respectively.
		(e) Total $-\Xi^{xxx}$ versus the Fermi energy $\mu$ at $\alpha=0$, for $g=1$ and $v_z=0.8v_f$. The black dot on the $\mu$ axis marks the node energy. Colored numbers give $v_f/g$ in units of $2.2\times10^5\,\mathrm{m/s}$ (see \suppref{C}).}
	\label{fig5}
\end{figure}

where $\xi^\dagger=(c_+^\dagger,c_-^\dagger)$, $\mathcal{H}_\ell=\hbar v_f(p_x\sigma_x+p_y\sigma_y)-\hbar v_zp_z\sigma_z$ is the linear term, $\mathcal{H}_2=(p_x^2-p_y^2)\sigma_x-2p_xp_y\sigma_y$, and $\mathcal{H}_3=p_y(3p_x^2-p_y^2)\sigma_z$. The wavevector follows $\bm p=R(-\alpha)\bm k$, with $p_z=k_z$. Writing the two-band Hamiltonian as $\bm d\cdot\bm s$ gives $\varepsilon_\pm=\pm|\bm d|$ ($\bm s=(\sigma_x,\sigma_y,\sigma_z)$), with Chern numbers $C=\pm1$ for the upper/lower band in the BC convention used here. The dispersions along the two crystal-frame cuts are $\varepsilon_{\pm,p_x}=\pm|\hbar v_fp_x+\lambda_2p_x^2|$ and $\varepsilon_{\pm,p_y}=\pm\sqrt{(\hbar v_fp_y)^2+\lambda_2^2p_y^4+\lambda_3^2p_y^6}$. These cuts and the cone at $p_z=0$ are shown in Fig.~\ref{fig5}(a)-(c). Both higher-order terms preserve $C_3$ and $C_{2x}$: $\mathcal H_2$ breaks $\mathcal T$, while $\mathcal H_3$ removes the additional $C_{2z}\mathcal T$ symmetry that would otherwise forbid the in-plane $\bm E\bm B$ response. For this 3D system, the magnetic coupling includes orbital magnetization as well as spin magnetization~\cite{Xiao2010}. We therefore take $Q=B^x$ and $q=g\mu_B\sigma_x+eL^x/(2m)$, with $L^x=m(yv^z-zv^y)$, where $m$ is the effective mass and $\bm L$ is the orbital angular momentum of the electron.

The response kernel still follows Eq.~\ref{eq8}. Both the $\langle\partial\bar{\mathfrak D}\rangle$ and $\langle AAq/\varepsilon\rangle$ transport channels contain contributions from spin and orbital magnetization. Specifically, $\langle\partial\bar{\mathfrak D}\rangle\sim\partial_a\bar{\mathfrak D}_{i,\mathrm{spin}}^{bx}+\partial_a\bar{\mathfrak D}_{i,\mathrm{orb}}^{bx}$, with the explicit expressions

\begin{equation}
\begin{aligned}
\partial_a\bar{\mathfrak D}_{i,\mathrm{spin}}^{bx}
={}&\frac{i g\mu_B}{2}\partial_a\!\left[\frac{\bm d\cdot(\partial_b\bm d\times\bm e_x)}{|\bm d|^3}\right]\\
\partial_a\bar{\mathfrak D}_{i,\mathrm{orb}}^{bx}={}&\frac e{8\hbar}\partial_a\!\left(\partial_y\widehat{\bm d}\cdot\partial_b\partial_z\widehat{\bm d}-\partial_z\widehat{\bm d}\cdot\partial_b\partial_y\widehat{\bm d}\right)
\end{aligned}
\label{eq14}
\end{equation}

where $\widehat{\bm d}=\bm d/|\bm d|$ and $i=\pm1$ labels the bands. The full expressions for both transport channels are given in \suppref{A}. For in-plane indices, $C_{2x}$ forbids $\Xi^{yxx}_0$, and $C_3$ constrains the $\Xi^{xxx}_\alpha=\Xi^{xxx}_0\cos3\alpha$ and $\Xi^{yxx}_\alpha=\Xi^{xxx}_0\sin3\alpha$. The total response in Fig.~\ref{fig5}(d) follows this threefold angular spectrum. Eq.~\ref{eq14} gives $\partial_a\bar{\mathfrak D}_{+,\mathrm{spin}}^{bx}=-\partial_a\bar{\mathfrak D}_{-,\mathrm{spin}}^{bx}$ and $\partial_a\bar{\mathfrak D}_{+,\mathrm{orb}}^{bx}=\partial_a\bar{\mathfrak D}_{-,\mathrm{orb}}^{bx}$. The $\langle AAq/\varepsilon\rangle$ channel has the same band-index relations. The spin and orbital responses are therefore weighted by $f_{-,0}^{(0)}-f_{+,0}^{(0)}$ and $f_{-,0}^{(0)}+f_{+,0}^{(0)}$, respectively. Since $\varepsilon_\pm=\pm|\bm d|$, the identity $f_{\pm,0}^{(0)}(-\mu)=1-f_{\mp,0}^{(0)}(\mu)$ makes the spin response kernel $\Xi_{\mathrm{spin}}^{xxx}(\mu)$ even in $\mu$, whereas the orbital response kernel $\Xi_{\mathrm{orb}}^{xxx}(\mu)$ is odd. Dimensional analysis gives the same results near the node: the leading angular-averaged spin and orbital response kernels scale as $p^{-1}$ and $p^{-2}$, with $p=|\bm p|$ (see \suppref{A}). Meanwhile, the 3D measure $p^2{\rm d}p$ and $p_f\propto|\mu|$ give $\Xi_{\mathrm{spin}}^{xxx}(\mu)\propto\int p\,{\rm d}p\propto\mu^2$ and $\Xi_{\mathrm{orb}}^{xxx}(\mu)\propto\int {\rm d}p\propto\mu$~\cite{Du2025Bilinear}.

The Fermi energy dependence $\Xi^{xxx}(\mu)$ thus manifests odd when the orbital contribution dominates and even when the spin contribution dominates. And the gradient ratio near Fermi energy satisfies $|\partial_\mu\Xi_{\mathrm{orb}}^{xxx}(\mu)/\partial_\mu\Xi_{\mathrm{spin}}^{xxx}(\mu)|\propto m_ev_fv_z/(g|\mu|)$, where $m_e$ is the bare electron mass (see \suppref{A}). Reducing $v_f$ and $v_z$ in the linear term, or increasing $g$, enhances the relative spin contribution. Fig.~\ref{fig5}(e) compares different values of $v_f/g$. As $v_f/g$ decreases, the total response evolves from an orbital-dominated slope toward a maximum corresponding to the spin contribution. In a nutshell, the angular spectrum and Fermi energy dependence probe magnetic symmetry along with the relative spin and orbital magnetization contributions.

\section{Conclusion}
\label{sec4}
We have developed a G-QG framework using a semiclassical approach by extending the QG parameter space to capture the combined effects of driving sources and internal gauge transformations on nonequilibrium response. Within this framework, we obtain a complete description of the 2nd-order nonlinear response to a single driving source and identify a longitudinal transport contribution that can remain nonzero in the clean limit $\omega\tau\gg1$. We further propose a rectification construction driven by $\bm{E}Q$ and derive two transport channels: the band-normalized G-QM dipole, $\langle\partial\bar{\mathfrak{D}}\rangle$, and the electric field correction to the G-BC, $\langle AAq/\varepsilon\rangle$.

Using $\bm{E}B$ and $\bm{E}E^z$ rectification, we probe fingerprints of magnetic symmetry at AM/TI heterostructure interfaces and establish identification criteria from the $C_m$ rotational structure of their angular spectra. We also develop a non-Abelian framework for DFT calculations in SOC systems and analyze angular spectra that reflect crystalline symmetries. Finally, in the symmetry-protected Weyl semimetal considered here, the response kernel contains contributions from both spin and orbital magnetization, whose Fermi energy dependences exhibit distinct parity fingerprints. Specifically, a dominant spin contribution produces a pronounced parabolic extremum near the Weyl node, whereas a dominant orbital contribution produces a linear Fermi energy dependence. G-QG thus guides the design of rectifiers that probe material symmetries and magnetization properties through flexible combinations of driving sources and observables.

\section{Acknowledgements}
This work was supported by the Ministry of Science and Technology, China, The New Cornerstone Foundation, the State Key Laboratory of Quantum Information Technologies and Materials, and the Hong Kong Research Grants Council through
Grants No. MOST23SC01-A, No. RFS2021-6S03, No.
6C6053-23G, No. AoE/P-701/20, AoE/P-604/25R, No.
16309223, No. 16311424, and No. 16300325.

\nocite{Supplementary}

\bibliography{references}
\end{document}